\documentclass[aps,prl,nobibnotes,twocolumn,superscriptaddress,longbibliography]{revtex4-2}
\usepackage{amsfonts}
\usepackage{mathrsfs}
\usepackage{amsmath}
\usepackage{color}
\usepackage{natbib}
\usepackage{graphicx}
\usepackage{bm}
\usepackage{amssymb}
\usepackage{xspace}
\usepackage{epstopdf}
\usepackage{dcolumn}
\usepackage{multirow}
\usepackage[colorlinks=true, letterpaper=true, pdfstartview=FitV, linkcolor=blue, citecolor=blue, urlcolor=blue]{hyperref}
\usepackage{wrapfig}
\usepackage{comment}


\begin{document}
\title{Altermagnetic Canalization of Light}

\author{Haiyu Meng}
\email{phymhy@xtu.edu.cn}
\affiliation{School of Physics and Optoelectronics, Xiangtan University, Xiangtan 411105, China}

\author{Jingming Wang}
\affiliation{School of Physics and Optoelectronics, Xiangtan University, Xiangtan 411105, China}

\author{Huanhuan Yang}
\affiliation{Science, Mathematics and Technology (SMT) Cluster, Singapore University of Technology and Design, Singapore 487372, Singapore}

\author{\\Zhengting Wu}
\affiliation{Department of Electrical and Computer Engineering, National University of Singapore, Singapore, Singapore}

\author{Jianfeng Chen}
\affiliation{State Key Laboratory for Mesoscopic Physics, Frontiers Science Center for Nano-optoelectronics, New Cornerstone Science Laboratory, School of Physics, Peking University, Beijing 100871, China.}

\author{Cheng-Wei Qiu}
\email{eleqc@nus.edu.sg}
\affiliation{Department of Electrical and Computer Engineering, National University of Singapore, Singapore, Singapore}

\author{Yee Sin Ang}
\email{yeesin\_ang@sutd.edu.sg}
\affiliation{Science, Mathematics and Technology (SMT) Cluster, Singapore University of Technology and Design, Singapore 487372, Singapore}

\begin{abstract}

A waveguide confines light to its own real-space structure. Canalization lifts this spatial constraint by guiding light using \emph{momentum-space structure}, where band geometry steers the beam, enabling light to be guided at any position in the bulk. Here we show that an altermagnetic photonic crystal exhibits \emph{altermagnetic canalization}, in which light of opposite helicities is canalized along two orthogonal directions. This helicity-contrasting canalization arises from an \emph{altermagnetic steep-flat band}: (i) the band is steep along one direction, along which light propagates; (ii) it is nearly flat along the orthogonal direction, which suppresses transverse spreading, so that light is canalized; and (iii) altermagnetic symmetry rotates the steep-flat orientation by $90^\circ$ between opposite helicities --- the two helicities are thus canalized along orthogonal directions. Full-wave simulations of a gyromagnetic Lieb photonic crystal at microwave frequencies confirm both the altermagnetic steep-flat band and the altermagnetic canalization. As each helicity is canalized toward its own pair of edges, the transverse position and handedness of an excitation source can be extracted via a cross-strip readout, leading to pattern recognition and helicity-resolved imaging. Unbalancing the two bias fields further turns the crystal into a photonic ferrimagnet, in which only one helicity is canalized. These findings bring altermagnetic order into flat-band photonics and suggest $\mathcal{C}_4\mathcal{T}$ symmetry as a general route to helicity- and spin-contrasting canalization in other altermagnetic wave systems.

\end{abstract}

\maketitle

\begin{figure}[t]
\centering
\includegraphics[width=\columnwidth]{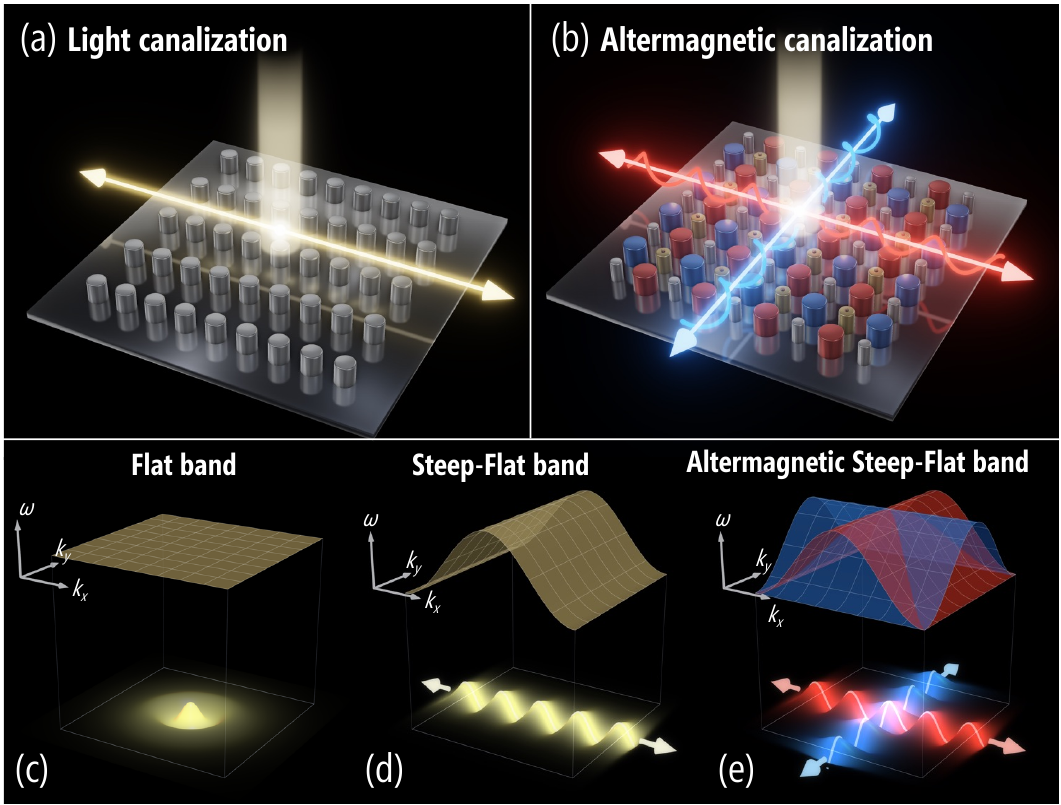}
\caption{Altermagnetic canalization of light. (a)~Conventional canalization where light propagates as a narrow beam along one direction.
(b)~Altermagnetic canalization canalizes opposite helicities (red, blue) along orthogonal directions.
Band geometry and their real-space wave propagation profile: (c)~Flat band, where light stays localized; (d)~Steep-flat band, which gives light canalization; and (e)~Altermagnetic steep-flat band, whose steep and flat directions are rotated by $90^\circ$ between the two helicities, giving rise to altermagnetic canalization.}
\label{fig:concept}
\end{figure}

\textit{\textcolor{blue}{Introduction.--}} Altermagnetism is an emerging class of magnetism synergizing the strengths of ferromagnetism and antiferromagnetism. Despite having zero net magnetization, an altermagnet breaks $\mathcal{P}\mathcal{T}$ symmetry and thus hosts spin-split bands, offering a route to spintronic device applications in a fully compensated magnetic platform~\cite{Smejkal2022a,Smejkal2022b,bai2024altermagnetism,song2025altermagnets,liu2026symmetry,zeng2026classification,zhang2026arpes,cheong2025altermagnetism,jungwirth2026symmetry,mazin2022altermagnetism,ma2021multifunctional,chen2026altermagnetism,Smejkal2020,jiang2025metallic,wang2024electric,chen2023giant,che2024realizing,zeng2024description,naka2025altermagnetic}. As altermagnetism is symmetry-driven and independent of the fermionic nature of electrons, altermagnetic order has recently been extended to classical-wave and bosonic systems such as photonic and acoustic crystals. An alternating arrangement of gyromagnetic or chiral materials has realized $d$-wave altermagnetism as well as orbital altermagnetism in \emph{photonic altermagnets}~\cite{chen2026altermagnetic,qiu2026orbital,kim2026photonic}, establishing photonic crystals as another frontier beyond electronic crystals for exploring altermagnetism, whose design flexibility could greatly enrich the phenomenology of altermagnetism.

\begin{figure*}[t]
\centering
\includegraphics[width=\textwidth]{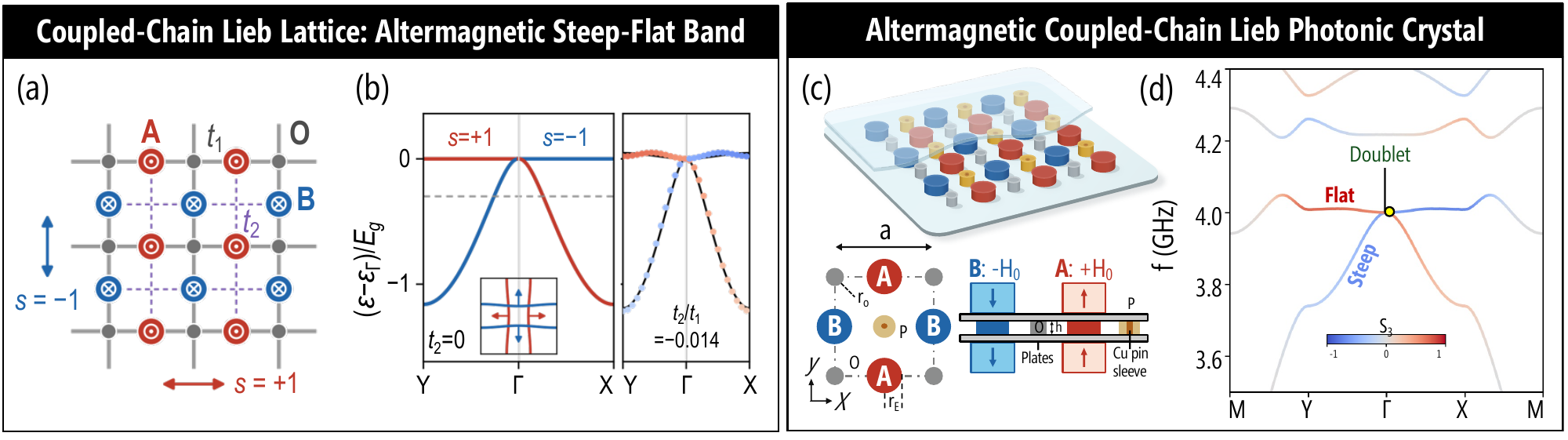}
\caption{Altermagnetic steep-flat band model and photonic crystal realization.
(a)~Coupled-chain Lieb altermagnet: hub O, and sites A ($\odot$) and B ($\otimes$) with opposite moments on the $x$ and $y$ bonds; $t_1$ is the hub--edge hopping and $t_2$ the coupling between chains.
(b)~Left: model bands for $t_2=0$, showing the altermagnetic steep-flat band. Inset: isofrequency lines at $0.3E_g$ below the doublet (dashed line), with the group velocities (arrows). Right: model bands (dashed lines) fitted to the full-wave bands of (d) (dots), with $E_g=212$~MHz, $t_1=168$~MHz and $t_2=-2.4$~MHz.
(c)~Photonic crystal design: YIG rods A and B, biased by $\pm H_0$, and an unbiased rod O between two metal plates, with a copper pin P in a dielectric sleeve at the cell centre.
(d)~Band structure of (c) coloured by the Stokes parameter $S_3$ of the in-plane magnetic field.}
\label{fig:model}
\end{figure*}

As band structure is inherently linked to wave propagation, the altermagnetic helicity-split bands have been proposed for beam manipulation, such as helicity splitting and filtering \cite{kim2026photonic,cao2026mirror,ji2026pseudo,meng2026photonic}. A more basic operation, guiding light along a narrow path, has not been explored with altermagnetic bands. Light guiding commonly relies on a \emph{real-space structure}, such as line-defect waveguides \cite{notomi2010manipulating,zhou2023chip,joannopoulos1997photonic}, coupled-resonator chains \cite{morichetti2012first}, or topological edge states \cite{st2017lasing,li2018topological,xiao2017observation}. The path is fixed by the structure --- light can be guided only within the structure itself. Light can also be guided using \emph{momentum-space structure}, where band geometry alone guides the light  (Fig. 1). For instance, light does not propagate in a flat band due to its zero group velocity [Fig. 1(c)]. However, for a \emph{steep-flat band} that is steep along one direction but nearly flat along the orthogonal one [Fig. 1(d)], light propagates along the steep direction due to the non-zero group velocity, while exhibiting minimal spreading along the orthogonal direction as restricted by the zero group velocity of the flat dispersion [Fig. 1(a)]. Such light guiding effect, mediated by \emph{momentum-space structure}, is known as \emph{canalization} \cite{yermakov2021surface,li2020collective,liu2025long,aghashirinov2026intrinsic,cummer2016controlling,tokura2018nonreciprocal} and is intrinsic to the system --- a source placed anywhere in the crystal launches a canalized beam without being restricted by any real-space structure.
Whether altermagnetic order can lead to helicity-contrasting canalization remains unexplored.

Here we show that altermagnetic order produces an \emph{altermagnetic canalization} effect, in which light of opposite helicities is canalized along two orthogonal directions [Fig.~1(b)]. Such helicity-contrasting canalization arises from the \emph{altermagnetic steep-flat band}, whose steep-flat orientation is rotated by $90^\circ$ between the two helicities, thus leading to the orthogonal propagation of opposite helicities [Fig.~1(e)]. We demonstrate the altermagnetic steep-flat band and the altermagnetic canalization in a Lieb photonic crystal of gyromagnetic rods, whose opposite magnetizations are related by $\mathcal{C}_4\mathcal{T}$ symmetry. Unbalancing the two bias fields breaks this symmetry, leading to only one helicity being canalized. Because each helicity is sent to its own pair of edges in a finite lattice, the transverse position and the helicity of an excitation source can be read out by cross-strip detection along the edges. As a proof of concept, we show that the edge readings can identify the helicity of a source and its transverse position, and can further recognize source patterns. Our results demonstrate the synergies of altermagnetism and photonic flat bands for light guiding, thus unveiling the role of altermagnetic order as a design principle for flat-band photonics.

\begin{figure*}[t]
\centering
\includegraphics[width=\textwidth]{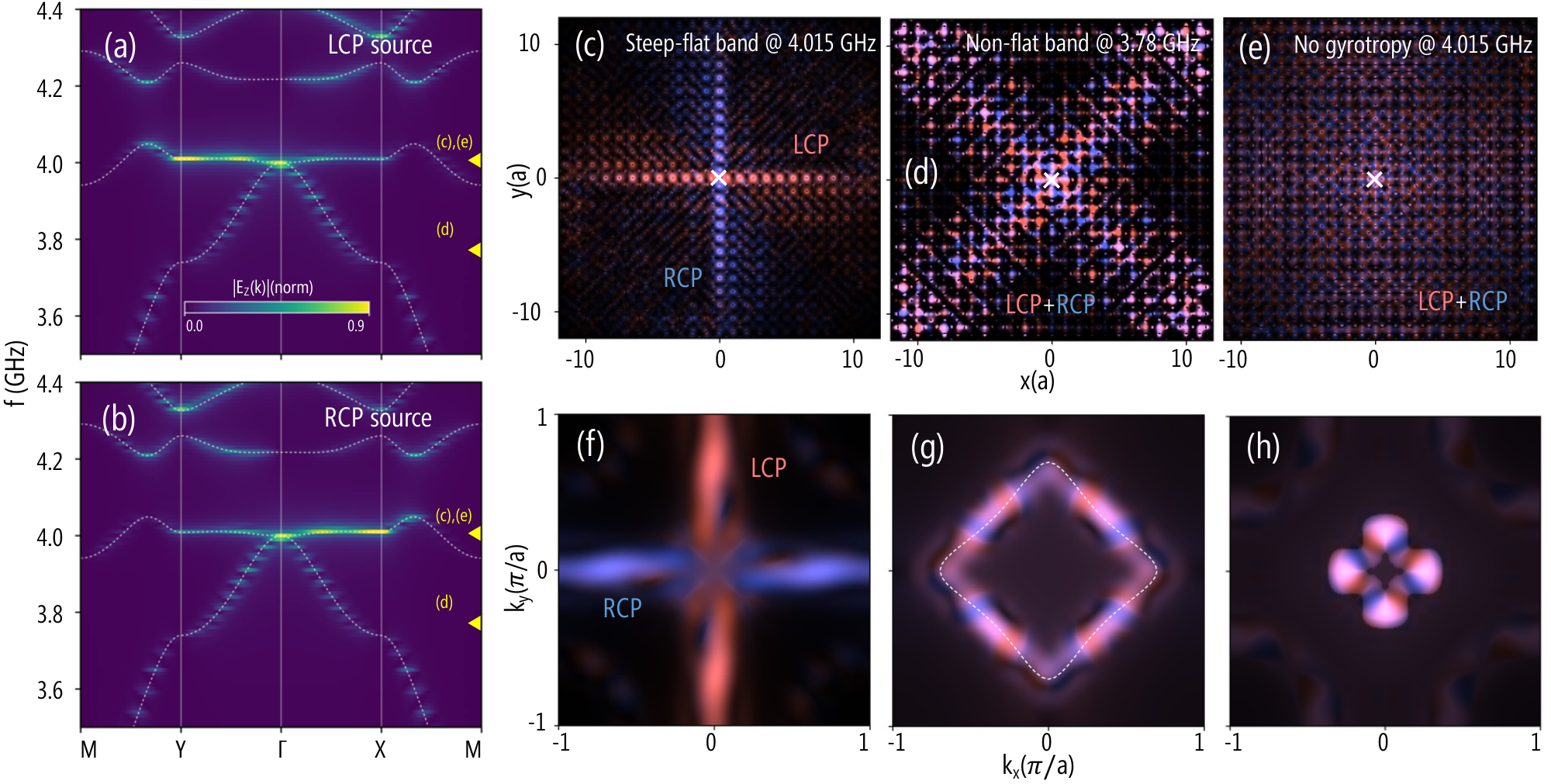}
\caption{Altermagnetic canalization of light.
(a),~(b)~Fourier amplitude $|E_z(\mathbf{k})|$ of the field in a crystal of $24\times24$ unit cells driven at its center by a left circularly polarized (LCP) source~(a) and a right circularly polarized (RCP) source~(b), as a function of frequency along M--Y--$\Gamma$--X--M. Dotted lines: bands of Fig.~2(d). Arrowheads: the driving frequencies of the maps in (c)--(h), 4.015 and 3.78~GHz.
(c)~Field intensity $|E_z|^2$ at 4.015~GHz, on the steep-flat band, for the LCP source (red) and the RCP source (blue), overlaid; the cross marks the source.
(d)~The same at 3.78~GHz, below the steep-flat band.
(e)~The same at 4.015~GHz in the same crystal without gyrotropy and isotropic permeability $\mu_{\rm eff}=(\mu_r^2-\kappa^2)/\mu_r$.
(f)--(h)~Fourier transforms of (c)--(e) over the first Brillouin zone. In (f) each helicity occupies a straight line, perpendicular to its beam in (c). In (g) both helicities lie on the same closed, diamond-shaped isofrequency contour (dashed line). }
\label{fig:canalization}
\end{figure*}

\textit{\textcolor{blue}{Altermagnetic steep-flat band in coupled-chain Lieb lattice.--}} We first illustrate the concept of altermagnetic steep-flat band \cite{yang2026steep} with a coupled-chain Lieb lattice. The lattice has a hub site O at the corners of a square cell of side $a$, a site A on every bond along $x$ and a site B on every bond along $y$ [Fig.~2(a)]. A and B carry opposite magnetic moments, which are related by $\mathcal C_4\mathcal T$ symmetry: a $90^\circ$ rotation about a hub maps A onto B, and time reversal $\mathcal T$ reverses the moment. A wave with an internal degree of freedom $s=\pm1$ (e.g. the helicity of light, or electron spin) is described in the basis (O, A, B) by
\begin{equation}
H_s(\mathbf k)=\begin{pmatrix}
\varepsilon_0+\Delta+E_g & f_x & f_y\\
f_x^{*} & \varepsilon_0+s\Delta-d_2 & 0\\
f_y^{*} & 0 & \varepsilon_0-s\Delta+d_2
\end{pmatrix},
\label{eq:HLieb}
\end{equation}
with $f_{x,y}=2it_1\sin(k_{x,y}a/2)$ and $d_2=2t_2(\cos k_xa-\cos k_ya)$. Here $t_1$ is the hopping between the hub and its neighbours, $\pm s\Delta$ is the staggered exchange splitting produced by the altermagnetic order, and $E_g$ is the gap between the hub and the upper edge sites. The states of helicity $s=\pm1$ on A and B are degenerate at $\varepsilon_\Gamma=\varepsilon_0+\Delta$, forming a doublet that is protected by $\mathcal C_4\mathcal T$ symmetry.

For $\Delta\gg t_1$, the edge site that lies $2\Delta+E_g$ below the hub is too far detuned to be occupied, and each helicity moves on the chains formed by the hub and the other edge site: $s=+1$ on O--A--O chains along $x$, and $s=-1$ on O--B--O chains along $y$. This reduction is derived in the End Matter and tested against the full model in the Supplemental Material (SM)~\cite{SM}. We first consider $s=+1$. The band dispersion from the doublet is $\varepsilon_+(\mathbf k)=\varepsilon_\Gamma+\left(E_g-d_2\right)/2-R,$ with $R=\sqrt{(E_g+d_2)^2/4+4t_1^2\sin^2(k_xa/2)}$. We define $w\equiv\frac12[1+(E_g+d_2)/2R]\le1$ which represents the weight of the state on the A sites, and $u\equiv t_1^2/R-2t_2w$. The group velocity is $\mathbf v_+=\nabla_{\mathbf k}\varepsilon_+=-a\big(u\sin k_xa,\,2t_2w\sin k_ya\big)$, where the first term in the bracket describes the transport along the chains and the second term represents transverse transport between the neighboring chains mediated by A-site coupling $t_2$. For $t_2=0$, we obtain:
\begin{equation}
v_{+,x}=-\frac{at_1^2\sin k_xa}{R},\qquad v_{+,y}=0,
\label{eq:velLieb}
\end{equation}
with $R=\sqrt{E_g^2/4+4t_1^2\sin^2(k_xa/2)}$. The helicity $s=+1$ is thus canalized along $x$.

The helicity $s=-1$ follows from $\mathcal C_4\mathcal T$ symmetry, in which $\mathcal C_4$ exchanges A and B, and $\mathcal T$ reverses $s$, $\mathbf k$ and $\mathbf v$. A state of helicity $s$ at $\mathbf k$ therefore has a partner of helicity $-s$ at $\mathcal R\mathbf k$, where $\mathcal R(k_x,k_y)=(k_y,-k_x)$ is the $90^\circ$ rotation of the wave vector, with
\begin{equation}
\varepsilon_{-s}(\mathcal R\mathbf k)=\varepsilon_s(\mathbf k),\qquad
\mathbf v_{-s}(\mathcal R\mathbf k)=\mathcal R\,\mathbf v_s(\mathbf k).
\label{eq:C4T}
\end{equation}
Since $(\mathcal R\mathbf k)_y=-k_x$ and $\sin k_xa$ is odd, Eq.~(\ref{eq:velLieb}) gives:
\begin{equation}
v_{-,x}=0,\qquad v_{-,y}=-\frac{at_1^2\sin k_ya}{R},
\label{eq:velLieb_-}
\end{equation}
with $k_x$ replaced by $k_y$ in $R$. The velocity of one helicity is the velocity of the other rotated by $90^\circ$. Equation~(\ref{eq:C4T}) holds for any $\mathcal C_4\mathcal T$-symmetric crystal and guarantees that, if one helicity is canalized, the other is canalized along the orthogonal direction. The diagonal mirror $x\leftrightarrow y$, which exchanges A and B and reverses $s$, further gives $\varepsilon_{-s}(k_y,k_x)=\varepsilon_s(k_x,k_y)$, so the two helicities can differ only between the $x$ and $y$ axes.

\begin{figure*}[t]
\centering
\includegraphics[width=\textwidth]{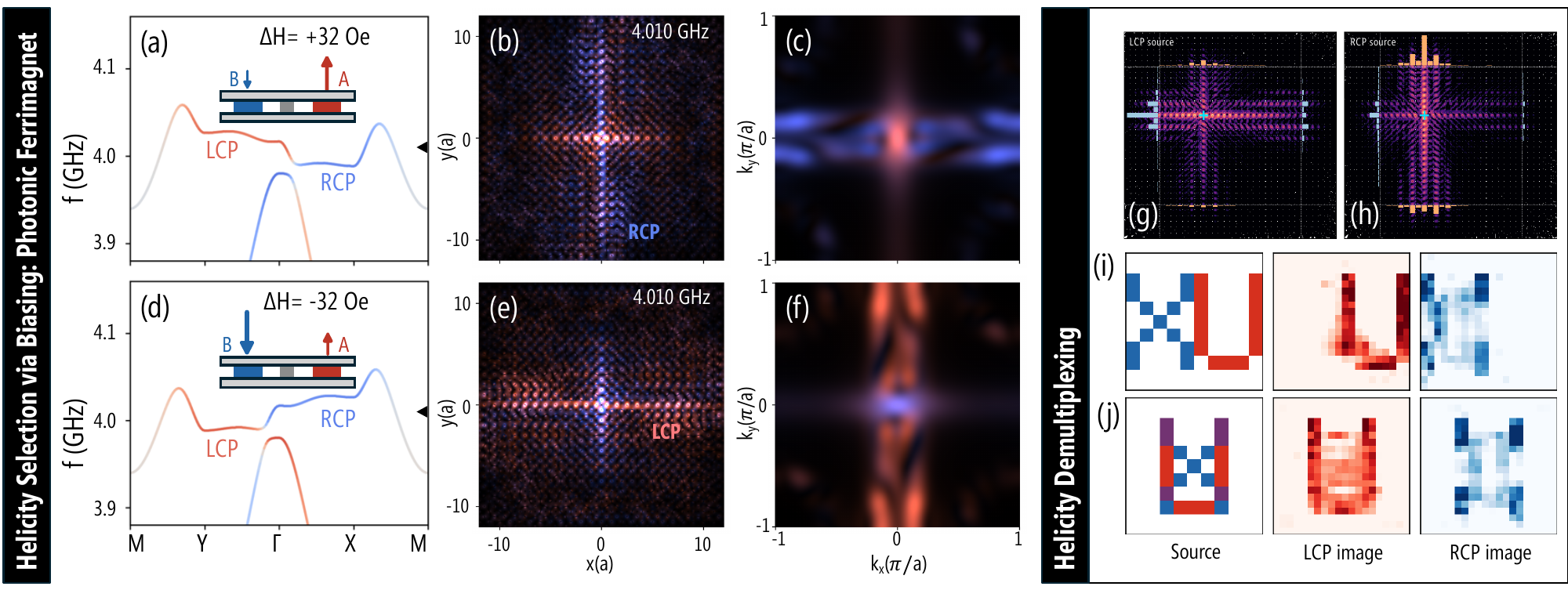}
\caption{Helicity selection and helicity demultiplexing.
(a)~Bands of the $\mathcal{C}_4\mathcal{T}$-broken crystal for a bias offset $\Delta H=+32$~Oe, with $|H_{A,B}|=H_0\pm\Delta H$ (inset). Arrowhead: driving frequency.
(b)~Field intensity $|E_z|^2$ at 4.010~GHz for the LCP (red) and RCP (blue) sources, on one colour scale.
(c)~Fourier transform of (b), each source scaled to its own maximum.
(d)--(f)~The same for $\Delta H=-32$~Oe.
(g),~(h)~Field intensity and edge readout in the symmetric crystal ($\Delta H=0$) for a single LCP source and a single RCP source. The LCP source lights the left and right edges, and the RCP source the top and bottom edges.
(i)~Letters X and U of RCP and LCP sources, respectively, placed side by side.
(j)~The same for the two letters but superposed. Purple denotes hubs that carry both helicities.}
\label{fig:bias}
\end{figure*}

\textit{\textcolor{blue}{Photonic altermagnet.--}} The coupled-chain Lieb lattice model can be realized in a photonic crystal composed of ferrite rods sandwiched between metal plates [Fig.~2(c)]. The plates are a distance $h=4.5$~mm apart, so that the electric field is uniform across the gap and points along the yttrium iron garnet (YIG) rods. We choose a lattice period $a=28.3$~mm. The edge rods A and B (radius $0.18a$) are magnetized in opposite directions by the bias fields $\pm H_0$, with $H_0=1600$~Oe, and the hub rod O (radius $0.09a$) is unbiased. The opposite biases give the two rods opposite gyrotropy and are related by $\mathcal C_4\mathcal T$ without net magnetization. The crystal is thus a photonic altermagnet. Rods A, B and O play the roles of the sites A, B and O of the lattice model, and the gyrotropy plays the role of the exchange splitting $\Delta$. A copper pin P (radius $0.03a$) in a dielectric sleeve ($\varepsilon=20$, radius $0.115a$) is placed at the centre of each cell, which tunes the coupling between neighbouring chains, the $t_2$ of the model, and thereby the flatness of the band. All parameters are listed in the SM~\cite{SM}.

Figure~2(d) shows the calculated band structures, coloured by the Stokes parameter $S_3$ of the in-plane magnetic field ($S_3>0$: left circular about $+z$, $s=+1$; $S_3<0$: right circular, $s=-1$). At $\Gamma$, two states of opposite helicity form a doublet at 4.00~GHz, protected by $\mathcal C_4\mathcal T$, whose square, $\mathcal C_2$, equals $-1$ on these $\mathcal C_2$-odd states. Away from $\Gamma$ the doublet splits into two branches. Along $\Gamma$--X the left-circular branch is steep, while the right-circular branch is flat. Along $\Gamma$--Y the two helicities exchange roles. The band thus exhibits the steep-flat geometry of Fig.~2(b), which enables light of helicity $s=+1$ to propagate along $x$, through the A rods, and light of helicity $s=-1$ along $y$, through the B rods. The lattice model reproduces these bands quantitatively along the $\Gamma$--X and $\Gamma$--Y axes [right panel of Fig.~2(b)], with $E_g=212$~MHz, $t_1=168$~MHz and $t_2=-2.4$~MHz~\cite{SM}. The ratio $|t_2/t_1|=0.014$ is close to the steep-flat limit $t_2=0$.

\textcolor{blue}{\textit{Altermagnetic canalization.--}} To test the canalization, we drive a crystal of $24\times24$ unit cells with a point-like circularly polarized source at its center and compute the field in full-wave simulations, which include magnetic and dielectric loss (End Matter). The Fourier amplitude of the field (End Matter) along M--Y--$\Gamma$--X--M for a left circularly polarized (LCP) and a right circularly polarized (RCP) source [Figs.~3(a) and 3(b)] follows the bands of Fig.~2(d) with a helicity-dependent weight. The LCP and RCP sources excite the flat segment along $\Gamma$--Y [Fig.~3(a)] and along $\Gamma$--X [Fig.~3(b)], respectively. Each source thus selects one branch of the altermagnetic steep-flat band.

At 4.015~GHz, the LCP and RCP sources launch a narrow beam along $x$ and $y$, respectively [Fig.~3(c)]. The beams stay narrower than one unit cell over their absorption length of about $3.6a$ (End Matter), without the spreading expected for a point source. In $\mathbf{k}$-space [Fig.~3(f)], the field of each helicity occupies a straight line, along $k_y$ and $k_x$ for LCP and RCP, respectively. All wave vectors on such a line share the same group-velocity direction normal to the line, which provides canalization (End Matter). The dependence of the canalization on loss, driving frequency and bias error is examined in the SM~\cite{SM}. To show that the canalization requires the altermagnetic order, we replace the gyrotropic permeability of the A and B rods by the isotropic effective permeability $\mu_{\rm eff}=(\mu_r^2-\kappa^2)/\mu_r$, which keeps the refractive index of the rods but removes the gyrotropy. Without gyrotropy, the steep-flat band is absent. At the same frequency, the field spreads over the whole crystal without forming beams [Fig.~3(e)], and its Fourier components lie on a small closed contour around $\Gamma$ [Fig.~3(h)]. The helicity-contrasting canalization in Fig.~3(c) is therefore produced by the altermagnetic order. Conventional canalization without helicity contrast [Fig.~1(a)] also occurs away from the steep-flat band. At 3.78~GHz, both sources launch beams along the diagonals [Fig.~3(d)], set by the nearly flat sides of a common diamond-shaped isofrequency contour [Fig.~3(g)].

\textit{\textcolor{blue}{Helicity selection via $\mathcal{C}_4\mathcal{T}$-breaking photonic ferrimagnet.--}} The two orthogonal beams of Fig.~3 are tied together by $\mathcal{C}_4\mathcal{T}$ symmetry, which makes the A and B rods equivalent. We break this symmetry by unbalancing the two bias fields, $|H_{A,B}|=H_0\pm\Delta H$. The rods remain oppositely magnetized, but their gyrotropic responses no longer compensate, and the photonic altermagnet is transformed into a \emph{photonic ferrimagnet}. The doublet at $\Gamma$ is no longer protected and splits the two helicities into two flat segments at different frequencies [Fig.~4(a)]. For $\Delta H=+32$~Oe, a source at 4.010~GHz lies about 6.5~MHz below the LCP flat segment. The RCP field is canalized along $y$ [Fig.~4(b)], with only the RCP `strip' in $\mathbf{k}$-space [Fig.~4(c)]. At equal source currents, the RCP source sends about five times more power than the LCP source through a one-cell strip on the $y$ axis at $|y|=6a$, whereas without the offset both helicities are canalized at this frequency~\cite{SM}. Reversing the offset to $\Delta H=-32$~Oe interchanges the two helicities, with only the LCP field canalized along $x$ [Figs.~4(d)--4(f)]. A small bias offset thus offers a tuning knob for helicity-selective canalization.

\textcolor{blue}{\textit{Helicity sensing and demultiplexing.--}} A canalized beam reaches the edge of the crystal with minimal spreading, thus enabling readout at the edge to encode the position of the excitation source. The altermagnetic steep-flat band further adds helicity contrast to such edge readout scheme. An LCP (RCP) source produces readout mainly at the left and right (top and bottom) edges [Figs.~4(g) and 4(h)]. We consider a crystal of $24\times24$ unit cells with 24 detectors on each edge, and place the sources on its central $20\times20$ hubs. The crystal sorts the two helicities onto different edge detectors, so the helicity of a single source and its row or column can be read directly from the 96 edge readings, without calibration (End Matter). With 1\% detector noise, the helicity is identified correctly in 90\% of the trials, and the row or column of the beam in all trials once the helicity is known. The helicity errors are confined to sources within two cells of the boundary of the source region~\cite{SM}.

Two overlapping pictures of opposite helicity can also be distinguished using the finite crystal. For mutually incoherent sources the readout is linear in the source powers, $m=Ax$, where the response matrix $A$ is calibrated by placing a single source of each helicity at each of the $20\times20$ hubs. A source pattern is then recovered from the 96 edge readings by non-negative least squares (End Matter). For letters X and U formed by RCP and LCP sources, respectively, placed side by side or superposed, each letter is reconstructed in its own helicity channel [Figs.~4(i) and 4(j)]. As a test of pattern recognition, we fit the readout to a dictionary of all $26\times26$ pairs of letters A--Z. With 1\% detector noise, both letters are identified in all side-by-side trials and in 99.9\% of the superposed trials~\cite{SM}. Images formed by linearly polarized sources, which excite both helicities, are recovered in the same way, with 93\% and 97\% of the hubs correct after thresholding (Fig.~S4 of the SM~\cite{SM}).

\textcolor{blue}{\textit{Conclusion.--}} We showed that altermagnetic order canalizes light of opposite helicities along orthogonal directions. The effect arises from an altermagnetic steep-flat band, in which $\mathcal{C}_4\mathcal{T}$ symmetry rotates the steep and flat directions by $90^\circ$ between the two helicities. A small bias imbalance breaks this symmetry and selects one canalized helicity. Because each helicity reaches its own pair of edges, the helicity of a source and its transverse position can be read out at the edges alone. As Eq.~(\ref{eq:C4T}) holds for any $\mathcal{C}_4\mathcal{T}$-symmetric crystal, other altermagnetic symmetries~\cite{cao2026mirror} and flat bands in other metamaterials~\cite{xia2026time,karki2023non,samak2024direct,gunnink2026surface,chen2026altermagnetism} may host further forms of helicity-contrasting wave guiding. Our findings establish altermagnetic order as a design principle for flat-band photonics.

\textit{\textcolor{blue}{Acknowledgment.---}}This work is supported by the National Natural Science Foundation of China (Grant No.~12604593), the Scientific Research Fund of Hunan Provincial Education Department (Grant No.~25C0072), and the Provincial Natural Science Foundation of Hunan (Grant No.~2026JJ50371). Y.S.A. acknowledges the support of the Kwan Im Thong Hood Cho Temple Early Career Chair Professorship and the Singapore Ministry of Education (MOE) Academic Research Fund (AcRF) Tier 2 Grant (MOE-T2EP50224-0021).

\bibliography{ref}

\end{document}